\pdfoutput=1

\documentclass[11pt]{article}

\usepackage[final]{acl}

\usepackage{times}
\usepackage{tcolorbox}
\usepackage{latexsym}
\usepackage{mathtools}
\usepackage{xspace}
\usepackage{algorithm}
\usepackage{algpseudocode}
\usepackage{amsmath}
\usepackage{float}
\usepackage{amssymb}
\usepackage{multirow}
\usepackage{booktabs}
\usepackage{array}
\usepackage{hyperref}
\usepackage{enumitem}
\usepackage{caption}
\usepackage{tabularx}
\usepackage{makecell}
\usepackage{pgfplots} 
\pgfplotsset{compat=1.18}

\usepackage[T1]{fontenc}

\usepackage[utf8]{inputenc}

\usepackage{microtype}

\usepackage{inconsolata}

\usepackage{graphicx}

\title{TENANT: Tenant-specific Evolution of Nomenclature for Accurate Network Triggering in Agentic Enterprise Search}

\newcommand{\name}{TENANT\xspace}

\author{Subhadip Maji \\
  Microsoft, Bangalore, India \\
  \texttt{subhadipmaji@microsoft.com}}

\setlist{nosep,leftmargin=*}

\begin{document}

\maketitle

\begin{abstract}
  Enterprise search intent detection suffers from a ``vernacular gap'' where static admin-defined metadata fails to capture tenant-specific aliases, and privacy constraints prohibit manually tuned per-tenant models. We propose \textbf{TENANT} (\textbf{T}enant-specific \textbf{E}volution of \textbf{N}omenclature for \textbf{A}ccurate \textbf{N}etwork \textbf{T}riggering), a self-evolving metadata framework. \name utilizes diversity-preserving clustering for semantic bootstrapping and a dissatisfaction-driven (DSAT) feedback loop to learn organizational vernacular. The resulting metadata descriptors\footnote{Descriptors are the individual units of metadata generated by \name, specifically the aliases (e.g., "HelpMeNext") and categories (e.g., "Hardware Support") that define the connector's intent profile.} are ranked using a UCB1-based rule that shares click feedback across descriptors in each routed profile and enforces a 300-token budget per connector. Offline, \name improved macro-F1 by 21.54\% relative to the production baseline. We ran two sequential four-week, user-randomized A/B tests across five tenants. In the second test, updating profiles rather than keeping the initial LLM extraction fixed increased click-through rate (CTR) by 23.8\% and reduced DSAT by 34.4\%. Compounding the two phases yields estimated changes of $+58.7\%$ in CTR and $-50.5\%$ in DSAT relative to production, rather than a direct comparison with the original baseline.
\end{abstract}

\section{Introduction}

Agentic Enterprise Search resolves queries through a two-step intent detection pipeline based on a tripartite ontology: a \textbf{Connector} bridges to third-party systems (e.g., ServiceNow), the \textbf{Connector Corpus} ($\mathcal{D}_C$) contains its indexed documents, and the \textbf{Connector Profile} ($P_C$) holds metadata (aliases/categories) for LLM routing. First, embedding similarities \cite{reimers2019sentence} between the query and $P_C$ retrieve top-$K$ candidate connectors. Second, these candidates and their metadata are injected into an LLM \cite{gpt5} for final intent detection, before ranking documents within the selected connector to generate a grounded response. The primary goal is maximizing accurate connector triggering.

However, this stack relies on static metadata, creating a critical ``alias gap.'' Administrators often default to generic domain summaries rather than tenant-specific profiles, meaning if a tenant internally renames ServiceNow to ``HelpMeNext,'' relevant queries fail to trigger. Furthermore, manual updates cannot scale with high-velocity shifts in organizational nomenclature. Resolving this is complicated by strict ``eyes-off'' privacy protocols that prohibit direct inspection of tenant data, rendering cross-tenant supervised fine-tuning both unscalable and non-compliant.

\begin{figure*}[t]
   \centering
   \includegraphics[width=0.8\textwidth]{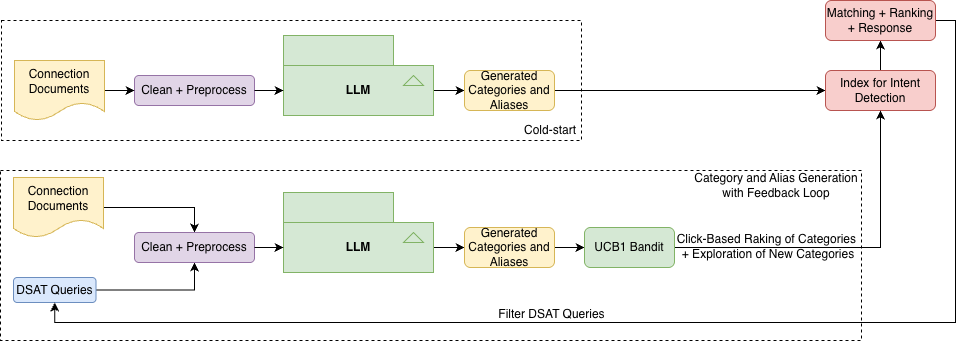}
   \caption{TENANT builds an initial connector profile from documents
   (top) and updates it using failed queries and click feedback (bottom).}
   \label{fig:system_architecture}
 \end{figure*}

To address this, we propose \textbf{\name} (\textbf{T}enant-specific \textbf{E}volution of \textbf{N}omenclature for \textbf{A}ccurate \textbf{N}etwork \textbf{T}riggering), a production-deployed, self-evolving metadata framework (Figure \ref{fig:system_architecture}). \name utilizes \textit{Diversity-Preserving Clustering} to automatically extract initial aliases and categories. To ensure currency, a \textit{DSAT Feedback Loop} identifies failed intents to generate new, privacy-compliant metadata. Finally, a \textit{UCB1-based multi-armed bandit (MAB)} optimizes these descriptors to operate within strict LLM token budgets, ensuring scalable, adaptive intent detection without manual retraining.

\section{Related Work}

 \name addresses source selection in retrieval-augmented generation \cite{lewis2020rag,gao2023retrieval}. Transformer-based language models \cite{vaswani2017attention,brown2020language} can draw on both internal knowledge and retrieved evidence \cite{asai2024sigir}, but retrieving that evidence first requires identifying the right source. Tool documentation helps guide this choice: EasyTool condenses existing descriptions \cite{yuan2024easytool}, while DRAFT refines them through model--tool interactions \cite{qu2025draft}. In enterprise search, local names may be absent from the documentation altogether. Rather than rewriting each query \cite{ma2023query} or changing when retrieval occurs \cite{jiang2023active}, \name updates connector profiles offline using failed queries and supporting documents. This resembles Doc2query \cite{nogueira2019doc2query}, but expands connector profiles with observed terminology rather than individual documents with predicted queries. We sample representative documents using sentence embeddings, clustering, and scalable similarity search \cite{reimers2019sentence,arthur2007k,johnson2019billion}. Selecting variable-length descriptors under a token budget connects our approach to combinatorial bandits \cite{chen2013combinatorial} and bandits with knapsacks \cite{badanidiyuru2013knapsacks}. We compare UCB1 \cite{auer2002finite} with Thompson sampling \cite{chapelle2011empirical} using feedback shared across each routed profile. Our deployment also faces the resource constraints of multi-tenant LLM serving \cite{li2024multi}. Unlike federated learning approaches that aggregate model updates across participants \cite{kairouz2021advances}, \name maintains each tenant's profiles independently without sharing updates. 

\section{Methodology}

The TENANT framework operates across two interleaved modes (see Figure \ref{fig:system_architecture}): a proactive bootstrapping phase for initial discovery and a reactive reinforcement phase for continuous optimization. By integrating LLMs for semantic extraction with MAB algorithms, the system maintains high-precision representational profiles that adapt to organizational nomenclature shifts over time. This dynamic approach is crucial as connector documents are updated frequently, and the distribution of user queries employ to reference them shifts over time. Without a mechanism to capture these dynamics, static categories are prone to rapid performance decay. 

It is crucial to note that the \name framework operates as a complementary offline layer rather than a replacement for real-time vector-based RAG. Within this offline pipeline, the primary unit of optimization is the connector profile, ($P_C$), a strictly constrained token budget of descriptors. The MAB algorithm continuously optimizes which descriptors occupy this profile to maximize the probability of accurate connector triggering (the routing decision) during agentic search.

\subsection{Bootstrapping and Metadata Extraction}
The bootstrapping phase addresses the ``cold start'' problem for new connectors (e.g., ServiceNow Knowledge Base, Azure DevOps Wiki) by performing a proactive analysis of the document corpus. Each connector $C$ is represented by a profile $P_C$ comprising high-level categories $\mathcal{K}_C$ and organizational aliases $\mathcal{A}_C$. To adhere to strict security requirements, all metadata evolution and extraction must occur entirely within each tenant's isolated data boundary, preventing any cross-pollination of organizational vernacular.

To accomplish this, an LLM extracts categories ($\mathcal{K}_C$) and aliases ($\mathcal{A}_C$) from the connector corpus ($\mathcal{D}_C$), subject to a strict 300-token limit per connector to maintain latency. For example, for a connector named \texttt{ServiceNowKB}, the system extracts aliases such as ``SnowKB'' or ``Internal KB'', and categories like ``Hardware Support'', ensuring metadata reflects actual usage rather than generic descriptions. The specific prompt template utilized for this semantic extraction is detailed in Appendix~\ref{sec:appendix_prompt}. 

\paragraph{Why 300 tokens?}
 The router evaluates the top four connector profiles in a single prompt. In our deployment, allowing more than 300 tokens per profile caused time to first token (TTFT) to exceed our latency target. We cannot rely on prefix caching to meet this target: the selected connectors and their order vary by query, and profiles from thousands of isolated tenants compete for space in the key--value cache. The extraction prompt requests concise output, but we enforce the limit through deterministic post-processing. If a generated profile exceeds 300 tokens, we remove whole descriptors starting with the lowest-ranked one until the profile fits the budget.

\subsection{Continuous Learning via DSAT Feedback}

We treat queries that return no results or receive negative feedback as dissatisfaction (DSAT) events. These queries account for approximately 1\% of search traffic. A DSAT event alone does not establish which connector, if any, could have answered the query.
 
 \paragraph{Identifying missed connectors.}
 For each failed query $q$, we evaluate every connector $C$ within the same tenant using the representative documents $R_C \subseteq \mathcal{D}_C$ selected by the clustering procedure in Section~3.4. This avoids scanning up to 2.3 million documents per connector. An offline LLM assigns $g(q,d)=1$ if document $d$ answers $q$, and $0$ otherwise. We define the connector-level relevance score as
 \[
   f(q,C) = \max_{d \in R_C} g(q,d).
 \]
 A score of zero means that no sampled document answered the query, not necessarily that the full corpus lacks an answer.
 
 \paragraph{Generating new descriptors.}
 For each connector, we retain only query--document pairs with $g(q,d)=1$ and group them into batches that fit the LLM context window. We provide the connector's existing description and current categories alongside each batch and instruct the LLM to propose only new aliases and categories. We do not append raw queries to the routing profile.
 
 \paragraph{Privacy and safety safeguards.}
 Because a descriptor derived from one user's query can affect routing for other users in the same tenant, tenant isolation alone is insufficient. Queries, documents, and generated descriptors are processed in a secure, ``eyes-off'' environment without human inspection. We instruct the generator to exclude personally identifiable information (PII) and extract only general functional intents. During both bootstrapping and DSAT updates, a separate LLM judge screens each proposed descriptor for PII, offensive or discriminatory language, sexually explicit or harmful content, and instruction-like text, including prompt injection. Only descriptors accepted by the judge enter the routing profile. Appendix~\ref{sec:feedback_prompts} provides the prompts for relevance assessment, descriptor generation, and safety screening.

\subsection{Metadata Optimization via MAB}

The router evaluates a connector's entire profile rather than individual descriptors. We therefore treat each alias or category as an arm, but select a set of arms subject to a 300-token constraint. We adapt the UCB1 index \cite{auer2002finite} to rank descriptors under this constraint.
 
 \paragraph{Trials and reward assignment.}
 Each time the router selects connector $C$, every descriptor $j$ active in its profile $P_C$ receives one trial. The shared reward $r_C$ is 1 if the user clicks a document from $C$ and 0 otherwise. For every active descriptor, we update its trial count $n_j$ and cumulative reward $S_j$ as follows:
 \[
   n_j \leftarrow n_j + 1, \qquad
   S_j \leftarrow S_j + r_C.
 \]
 We do not divide the reward among descriptors or require a lexical match. For example, if both ``SnowKB'' and ``Hardware Support'' are active, a click credits both even when the query mentions only ``SnowKB.''
 
 \paragraph{Ranking and exploration.}
 For descriptors with $n_j(t)>0$, we compute
 \begin{equation}
 \mathrm{UCB}_j(t) = \bar{X}_j(t) + \kappa
   \sqrt{\frac{\ln T(t)}{n_j(t)}} ,
 \end{equation}
 where $\bar{X}_j(t)=S_j(t)/n_j(t)$ is the observed click-through rate on routes for which $j$ was active, $T(t)$ is total search volume up to time $t$ rather than the number of routes to $C$, and $\kappa$ controls exploration. New descriptors with $n_j=0$ receive priority for initial exploration before the index is applied.
 
 \paragraph{Token-budget enforcement.}
 When adding new descriptors exceeds the budget, we remove the lowest-scoring descriptor, recompute the profile's token count, and repeat until the profile contains fewer than 300 tokens. Token length determines how many descriptors must be removed, not their ranking. We therefore evict a variable number of descriptors rather than a fixed percentage.
 
 \paragraph{Credit assignment.}
 The shared reward measures how often profiles containing a descriptor lead to clicks, not the descriptor's individual contribution. Descriptors that always appear together receive identical feedback. As the DSAT loop changes profile membership, their reward histories can diverge, but an irrelevant descriptor may still benefit from appearing alongside useful ones.

\subsection{Scalable Data and Diversity Control}
To efficiently process massive enterprise corpora and query logs, we implement a diversity-preserving clustering mechanism applied independently to the document set $\mathcal{D}_C$ and the historical query set $\mathcal{Q}$. We generate semantic embeddings for every item and partition them into clusters where the similarity between centroids $\mu_a, \mu_b$ is bounded by a threshold $s$: $\text{CosSim}(\mu_a, \mu_b) \leq s$. This constraint ensures the 300-token profile encapsulates a broad spectrum of intents while mitigating semantic redundancy. We utilized Spherical K-Means clustering with K-Means++ \cite{arthur2007k} initialization. To align with the LLM context window $W$, we derive the number of representative items $m$ per cluster dynamically as $m = \lfloor (W - O) / (N_{\text{clusters}} \cdot \text{AvgTokens}_{\text{doc}}) \rfloor$, where $\text{AvgTokens}_{\text{doc}}$ is the mean token count of individual documents, $O$ is prompt overhead and $N_{\text{clusters}}$ is the total number of clusters.

\section{Experimental Setup}

\subsection{Data and Connector Environments}
As production tenant queries and connector data are strictly ``eyes-off'' for security and privacy reasons, our offline evaluation utilized internal ``eyes-on'' queries, connectors, and respective documents to facilitate manual labeling and inspection. The study was conducted using 8 distinct data connectors (\textbf{ITSM Suite:} ServiceNow Knowledge Base, Tickets, and Catalogs; \textbf{Development Repositories:} Azure DevOps Wiki and Tickets; \textbf{Technical Guidance:} Microsoft Learn, Azure, Support), representing a diverse range of enterprise data structures and linguistic styles spanning 1.7k to 2.3M documents per connector. For evaluation, we sampled 90,380 unique eyes-on user queries from historical interaction logs. Ground truth for intent routing was established by five human annotators using a majority rule; queries with total inter-annotator disagreement were excluded from the final set. A single query may map to multiple connectors if relevant documents exist across connectors. Mean pairwise Cohen's $\kappa$ across the ten pairs of annotators was 0.94, representing a very high level of reliability in the manual labeling process.

\subsection{Implementation Details}
Although we experiment with 8 connectors, LLM context limits require selecting the top 4 candidates via embedding similarity for final reasoning to meet the latency target. TENANT utilizes generated categories and aliases for both the initial embedding-based retrieval and subsequent LLM matching. To support clustering at scale \cite{johnson2019billion}, we utilized the \textbf{FAISS} library for high-performance vector indexing and retrieval. The similarity threshold for cluster maintenance was fixed at $s = 0.15$. LLM temperature was set to $0$ for verification tasks to ensure reproducibility and $0.3$ for categorical extraction and alias generation to allow for semantic breadth.

\subsection{Metrics and Baselines}
We assess performance via a tiered system: \textbf{Offline} (Precision, Recall, macro-F1); \textbf{Online} (DSAT rate, CTR); and \textbf{Guardrail} (Latency, Cost, Session Volume). 

Our primary comparison involves: (1) \textbf{Production Baseline:} The current state-of-the-art enterprise search system, which relies on static metadata authored by domain experts, (2) Metadata enriched by generating categories and aliases once from document corpora (no feedback) and (3) \textbf{Proposed Framework, \name:} The complete implementation using optimal parameters. In this setup, categories and aliases are generated by an LLM from both connector documents\footnote{Connector documents are the actual corpus of records (articles, tickets, wiki pages) authored by employees within that specific tenant’s organization} and user queries. These categories and aliases are dynamically updated and pruned based on the UCB1 algorithm to reflect real-time performance.

\paragraph{Baseline vs. Metadata Enrichment}
In the current production baseline, every connector utilizes a generic administrative description. For example, the \texttt{SnowKB} description is: ``A ServiceNow (SNOW) Knowledge Base is a centralized repository that enables the creation, sharing, and management of articles for self-service support, troubleshooting, and task resolution''. In contrast, \name dynamically enriches these profiles with tenant-specific categories (e.g., OS upgrade, email setup) and organizational aliases (e.g., ReachOut, ADO). This tailors intent detection to the tenant's actual vernacular, significantly improving the accuracy of connector routing and subsequent document retrieval.

\section{Results}

We evaluate \name across three dimensions: (1) offline intent detection accuracy, (2) ablation studies isolating core architectural components (clustering, model selection, and budget optimization), and (3) live production A/B testing measuring CTR and DSAT impacts.

\subsection{Ground Truth Validation}
We evaluated the offline LLM relevance check described in Section~3.2 against human annotations. For the task of identifying relevant connectors for failed queries, the check achieved a precision of 0.947, a recall of 0.912, and an F1-score of 0.929. These metrics assess the quality of the connector labels used to generate new descriptors. They do not measure how often the updated router subsequently resolved a failed query.

We report subsequent offline results as averages over 10 independent runs. In Table~\ref{tab:results_main}, bold values indicate statistically significant improvements over the runner-up ($p < 0.005$). For the online A/B tests, Table~\ref{tab:online_results} reports separate $p$-values for each metric and phase.

\subsection{Primary Baseline Performance Analysis} 
As illustrated in Table~\ref{tab:results_main}, the \textit{Static LLM Extraction} baseline confirms that one-time LLM-based summarization is superior to manual administration, though its gains are primarily concentrated in Recall. Crucially, the complete \textbf{\name} framework provides a massive further lift to the overall F1-score. Notably, \name more than triples the precision improvement of the static approach. This significant delta validates our hypothesis that a reactive reinforcement cycle is necessary to prune noisy categories and capture the organization-specific nomenclature often missing from document corpora but present in user query patterns.

\begin{table}[ht]
    \centering
    \small
    \caption{Performance comparison of \name with respect to baselines. Metrics indicate relative percentage improvements over the Production Baseline.}
    \label{tab:results_main}
    \resizebox{0.9\columnwidth}{!}{
        \begin{tabular}{lccc}
            \toprule
            \textbf{Approach}& \textbf{Precision} & \textbf{Recall} & \textbf{F1} \\
            \midrule
            Production Baseline & $-$ & $-$ & $-$ \\
            Static LLM Extraction & $+3.95\%$ & $+15.51\%$ & $+10.77\%$ \\
            \midrule
            \textbf{\name} & $\mathbf{+13.16\%}$ & $\mathbf{+27.59\%}$ & $\mathbf{+21.54\%}$ \\
            \bottomrule
        \end{tabular}
    }
\end{table}

Beyond standard document-based baselines, we evaluated our framework against Query Rewriting (QR) strategies designed to bridge the vernacular gap at the query level. While a hybrid \name + QR approach achieves superior F1 gains, its production scalability is limited by significant latency overhead; a detailed performance comparison and discussion of these trade-offs are provided in Appendix~\ref{sec:appendix_qr}.

\subsection{Ablation Study}

\begin{table}[htbp]
\centering
\caption{Comprehensive Ablation Study: Impact of Design Choices, Model Selection, and MAB Algorithms}
\label{tab:ablation_merged}
\resizebox{\columnwidth}{!}{
\begin{tabular}{lccc}
\toprule
\textbf{Experimental Configuration} & \textbf{Precision} & \textbf{Recall} & \textbf{F1-Score} \\ \midrule
\textbf{Proposed Framework: \name} & $\textbf{-}$ & $\textbf{-}$ & $\textbf{-}$ \\ \midrule
\textit{Data Selection Logic} & & & \\
\quad $(-)$ Diversity Clustering $(+)$ Random Sampling & $-5.81\%$ & $-8.11\%$ & $-6.33\%$ \\ 
\textit{Generative Model (LLM) Delta} & & & \\
\quad $(-)$ GPT-5.1 $(+)$ GPT-4.1 & $-4.65\%$ & $-6.76\%$ & $-5.06\%$ \\ 
\textit{Embedding Resolution Delta} & & & \\
\quad $(-)$ OpenAI Large $(+)$ OpenAI Small Embedding & $-3.48\%$ & $-4.05\%$ & $-2.53\%$ \\
\quad $(-)$ OpenAI Large $(+)$ OpenAI Ada Embedding & $-8.14\%$ & $-8.11\%$ & $-7.59\%$ \\ 
\textit{Budget Optimization Logic} & & & \\
\quad $(-)$ UCB1 Bandit $(+)$ Static LLM Refresh & $-5.81\%$ & $-6.76\%$ & $-5.06\%$ \\ 
\textit{Optimization Algorithm Selection} & & & \\
\quad $(-)$ UCB1 Bandit $(+)$ $\epsilon$-greedy & $-4.07\%$ & $-5.81\%$ & $-5.00\%$ \\
\quad $(-)$ UCB1 Bandit $(+)$ Thompson Sampling & $-2.09\%$ & $-1.74\%$ & $-2.00\%$ \\ \bottomrule
\end{tabular}}
\end{table}

Table~\ref{tab:ablation_merged} reports relative changes from the full \name configuration when we replace one component at a time. Replacing diversity-preserving clustering with random sampling reduced recall by 8.11\% and macro-F1 by 6.33\%. Replacing GPT-5.1 with GPT-4.1 reduced macro-F1 by 5.06\%. Among the embedding models, replacing OpenAI Large with Small reduced macro-F1 by 2.53\%, while switching to Ada reduced it by 7.59\%. These results suggest that embedding choice matters for distinguishing closely related organizational intents, although the comparison does not isolate the effect of dimensionality. Finally, replacing UCB1 with a static LLM refresh reduced macro-F1 by 5.06\%, indicating that reward-based pruning improved routing under the same 300-token budget.

We also compared UCB1 with two alternative exploration strategies: $\epsilon$-greedy \cite{ucb_compare} and Thompson sampling \cite{chapelle2011empirical}. As detailed in Table \ref{tab:ablation_merged}, replacing UCB1 with an $\epsilon$-greedy approach results in a $5.00\%$ drop in F1-score, primarily due to higher variance in metadata selection. While Thompson Sampling performs closer to our optimal configuration ($-2.00\%$ F1 delta), it lacks the deterministic selection logic required for stable production deployment and predictable debugging in multi-tenant environments. These results validate that UCB1 provides the superior balance of exploration and exploitation for enterprise intent detection. 

\subsubsection{UCB1 Ablation}

We evaluated profile updates offline by replaying historical queries in chronological order. At each step, the router used the current connector profiles, each subject to the 300-token budget. We assigned a reward of 1 if the selected connector was among the query's human-labeled targets and 0 otherwise. As in Section~3.3, every active descriptor in the selected profile received one trial and the same reward. Unlike the production system, which uses document clicks, the simulation used routing correctness as a proxy for success. This allowed us to compare update strategies without assuming how users would have responded to a different routing decision.

\paragraph{Exploration Coefficient ($\kappa$):}
Table \ref{tab:ablation_kappa} shows that $\kappa = 0.10$ is optimal. Lower values lead to ``greedy'' stagnation, while higher values cause over-exploration of unverified metadata at the expense of high-performing intents.

\paragraph{Reward Update Frequency:}
We investigated how the cadence of reward updates impacts metadata relevance. As shown in Table \ref{tab:ablation_frequency}, \textbf{Daily} updates yielded the best performance as it provides the necessary smoothing to filter out high-frequency noise while remaining responsive enough to ``lock in'' new organizational vernacular identified through the DSAT feedback loop. Hour-level updates, while more frequent, introduced noise into the metadata profile by over-reacting to transient bursts of specific queries or intra-day anomalies. Conversely, a Weekly cadence resulted in a stale profile that failed to adapt to the high velocity of organizational change.

\begin{table}[htbp]
    \centering
    \begin{minipage}[t]{0.48\columnwidth}
        \centering
        \caption{Impact of ($\kappa$)}
        \label{tab:ablation_kappa}
        \resizebox{\linewidth}{!}{
        \begin{tabular}{cccc}
        \toprule
        \textbf{$\kappa$} & \textbf{Prec.} & \textbf{Rec.} & \textbf{F1} \\ \midrule
        $0.05$ & $-2.32\%$ & $-5.40\%$ & $-3.80\%$ \\
        \textbf{0.10} & \textbf{-} & $\textbf{-}$ & $\textbf{-}$ \\
        $0.25$ & $-4.65\%$ & $-2.70\%$ & $-2.53\%$ \\
        $0.50$ & $-9.30\%$ & $-4.05\%$ & $-5.06\%$ \\ \bottomrule
        \end{tabular}}
    \end{minipage}\hfill
    \begin{minipage}[t]{0.48\columnwidth}
        \centering
        \caption{Update Frequency}
        \label{tab:ablation_frequency}
        \resizebox{\linewidth}{!}{
        \begin{tabular}{lccc}
        \toprule
        \textbf{Freq.} & \textbf{Prec.} & \textbf{Rec.} & \textbf{F1} \\ \midrule
        Hour & $-4.65\%$ & $-5.40\%$ & $-3.80\%$ \\
        \textbf{Day} & $\textbf{-}$ & $\textbf{-}$ & $\textbf{-}$ \\
        Week & $-11.63\%$ & $-13.51\%$ & $-11.39\%$ \\ \bottomrule
        \end{tabular}}
    \end{minipage}
\end{table}

\subsubsection{Data Coverage and Selection Efficiency}
To evaluate the data efficiency of our framework, we analyzed the relative improvement in F1-score as a function of input data volume ($X\% \in [5, 100]$) for both documents and historical queries. In this protocol, metadata profiles generated from $X\%$ of the corpus are evaluated against the \textit{entire} query set. All results are reported as relative percentage improvements over the baseline performance of the \textit{Production Baseline} (static administrative metadata).

\begin{figure}[ht]
\centering
\resizebox{\columnwidth}{!}{
\begin{tikzpicture}
\begin{axis}[
    width=\columnwidth,
    height=4.0cm,
    xlabel={Data Coverage (\%)},
    ylabel={Rel. Improvement \\ vs. Prod (\%)}, 
    ylabel style={align=center, yshift=-5pt}, 
    xmin=0, xmax=105,
    ymin=0, ymax=30,
    xtick={0, 20, 40, 60, 80, 100},
    ytick={0, 10, 21.54, 30},
    legend pos=south east,
    ymajorgrids=true,
    grid style=dashed,
    mark size=1.5pt,
    title={\small Relative Efficiency vs. Prod.}
]

\addplot[
    color=blue,
    mark=*,
    line width=1.2pt
    ]
    coordinates {
    (5, 9.20)(10, 16.70)(20, 19.80)(30, 21.54)(40, 22.80)(50, 23.60)(60, 24.10)(75, 24.80)(80, 25.00)(90, 25.40)(100, 25.75)
    };
    \addlegendentry{Clustering}

\addplot[
    color=red,
    mark=triangle*,
    line width=1pt,
    dashed
    ]
    coordinates {
    (5, 2.60)(10, 8.80)(20, 11.20)(30, 13.50)(40, 15.60)(50, 17.10)(60, 17.80)(75, 18.47)(80, 20.30)(90, 23.50)(100, 25.75)
};
    \addlegendentry{Random}
    
\end{axis}
\end{tikzpicture}}
\caption{Relative performance lift normalized to the current Production Baseline.}
\label{fig:coverage_convergence}
\end{figure}
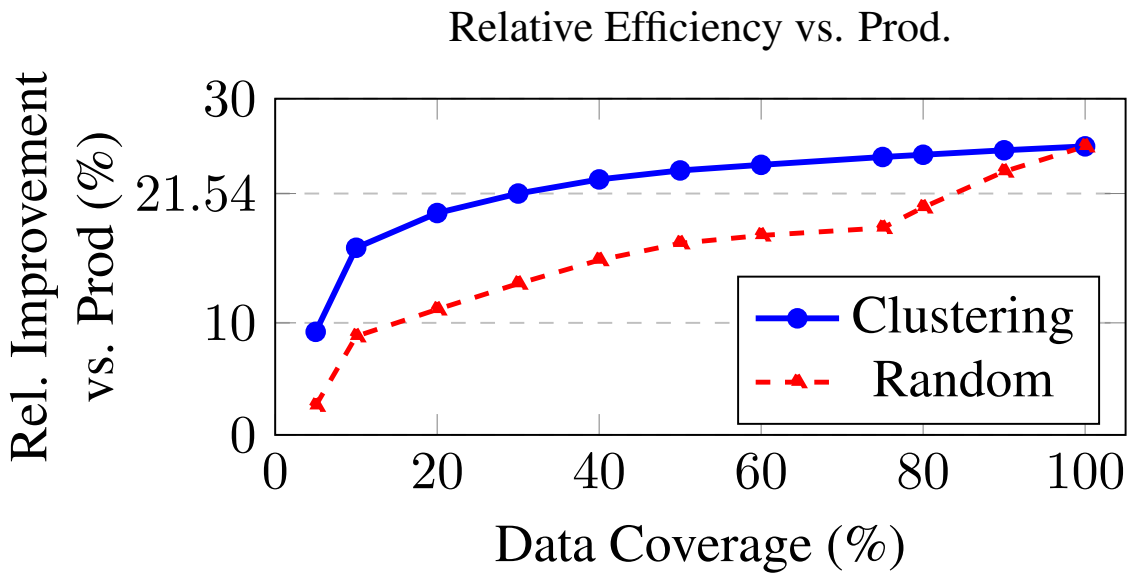

Figure~\ref{fig:coverage_convergence} shows that clustering provided the greatest benefit at lower input coverage. At 30\% coverage, clustering improved macro-F1 by 21.54\% relative to production, compared with 13.50\% for random sampling. Clustering thus captured approximately 84\% of the gain achieved at full coverage (25.75\%) using only 30\% of the available inputs. At 75\% coverage, the gains were 24.80\% for clustering and 18.47\% for random sampling, a gap of 6.33 percentage points. Both methods reached the same performance at full coverage.

\subsection{Qualitative Analysis}
To ground the quantitative gains in real-world utility, Appendix~\ref{sec:appendix_qualitative} provides a comparative qualitative analysis of query resolution between the production baseline and \name. The case study illustrates how standard administrative metadata fails when organizations utilize idiosyncratic naming conventions (e.g., ``HelpMeNext'') or highly specific document categories (e.g., ``Error 404''). Conversely, \name successfully bridges this vernacular gap by proactively extracting nuanced, tenant-specific semantic aliases and categories directly from the corpus to ensure accurate routing.

\subsection{Online A/B Testing Results}

\paragraph{Experimental design.}
 We ran two sequential A/B tests across five pilot tenants, each lasting four weeks. All users in each tenant participated. Within each tenant, we randomly assigned users to control and treatment groups in a 50/50 split. The unit of randomization was the user, not the session or tenant. Each tenant's experiment ran independently, with connector profiles generated and maintained entirely within that tenant's data boundary.
 
 Phase~I compared static LLM extraction (T1) with the production control (C), which used administrator-authored profiles. After deploying T1, we used it as the control in Phase~II and compared it with the full \name framework (T2). Phase~II thus measured the incremental benefit of updating and pruning descriptors beyond one-time extraction.

\begin{table}[ht]
    \centering
    \caption{Relative performance gains across sequential deployment phases.}
    \label{tab:online_results}
    \resizebox{\columnwidth}{!}{
        \begin{tabular}{lcccc}
            \toprule
            \multirow{2}{*}{\textbf{Phase / Comparison}} & \multicolumn{2}{c}{\textbf{Success Metrics ($\Delta$)}} & \multicolumn{2}{c}{\textbf{Guardrails ($\Delta$)}} \\
            \cmidrule(lr){2-3} \cmidrule(lr){4-5}
            & \textbf{CTR} & \textbf{DSAT} & \textbf{Latency} & \textbf{Cost} \\
            \midrule
            \textit{Phase I: T1 vs. Control} & \makecell{$\textbf{+28.2\%}$\\ \small($p=.03$)} & \makecell{$\textbf{-24.5\%}$\\ \small($p=.04$)} & \makecell{+2.1\%\\ \small($p$=.12)} & \makecell{\textbf{+10.0\%}\\ \small($p$=.02)} \\ 
            \textit{\textbf{Phase II: T2 vs. T1}} & \makecell{\textbf{+23.8\%}\\ \small($p$=.01)} & \makecell{\textbf{$-$34.4\%}\\ \small($p$=.009)} & \makecell{+2.0\%\\ \small($p$=.15)} & \makecell{\textbf{+9.1\%}\\ \small($p$=.04)} \\ \midrule
            \textit{Cumulative estimate} & +58.7\% & $-$50.5\% & +4.2\% & +20.0\% \\
            \bottomrule
        \end{tabular}
    }
\end{table}

\paragraph{Direct comparisons.}
 As shown in Table~\ref{tab:online_results}, static extraction increased CTR by 28.2\% and reduced DSAT by 24.5\% relative to the production control. In Phase~II, the full \name framework increased CTR by a further 23.8\% ($p=.01$) and reduced DSAT by 34.4\% ($p=.009$) relative to static extraction. These incremental gains came with a 2.0\% increase in latency and a 9.1\% increase in token cost.
 
 \paragraph{Cumulative estimates.}
 We compound the relative changes across phases rather than adding them. For CTR, $(1.282 \times 1.238 - 1)$ yields a 58.7\% increase. For DSAT, $(0.755 \times 0.656 - 1)$ yields a 50.5\% reduction. These estimates assume that the Phase~I effects carried over to Phase~II. Neither figure comes from a direct randomized comparison of T2 with the original production control.
 
 \paragraph{Latency.}
 With the production baseline's median (p50) latency normalized to $1.00\times$, the treatment median was approximately $1.04\times$ and remained within our sub-second service-level target.

\paragraph{Worldwide production expansion.}
 Following the five-tenant pilot, we deployed \name to 113 additional enterprise tenants. During this rollout, we observed a 61.3\% increase in CTR and a 51.9\% reduction in DSAT, alongside increases of 4.3\% in latency and 18.9\% in token cost. The product team accepted the additional cost given the observed improvements in CTR and DSAT. We report these figures as descriptive rollout metrics, separate from the randomized comparisons in Table~\ref{tab:online_results}.

\subsection{Evaluation on Public Benchmarks}

We evaluated connector routing on 649 utterances from the public \texttt{EnterpriseOps-Gym} benchmark \cite{enterpriseopsgym}. We configured seven connectors using a combination of public corpora and internal documentation, as detailed in Appendix~\ref{sec:appendix_public}. On this task, \name achieved an absolute macro-F1 of 0.81, compared with 0.68 for the production baseline and 0.76 for static LLM extraction.

\section{Conclusion and Future Work}

\name adapts enterprise search to local terminology by updating connector profiles without retraining the router. One-time extraction from representative documents improved macro-F1 by 10.77\% over the production baseline, even before user feedback was available. In Phase~II of the online pilot, continuously updating these profiles increased CTR by 23.8\% and reduced DSAT by 34.4\% relative to static extraction, at the cost of 2.0\% higher latency and 9.1\% higher token usage. Future work will explore \textit{hierarchical bandit structures} to scale beyond token constraints and \textit{multi-modal reward signals} (e.g., document dwell time) to further refine the reinforcement loop.

\section*{Acknowledgements}
We acknowledge using Gemini for editorial assistance while maintaining full ownership of all scientific contributions.

\section{Limitations}
While \name significantly improves intent detection, it is constrained by several operational and architectural factors. First, the strict 300-token metadata budget per connector forces a trade-off between semantic breadth and specificity, which may limit the representation of highly complex, heterogeneous information silos. Second, the efficacy of the proactive semantic bootstrapping phase is heavily dependent on the initial quality and descriptiveness of the document corpus; sparse, poorly authored, or highly structured data (e.g., pure tabular databases) can result in a sub-optimal cold start. Third, the UCB1 algorithm requires a convergence period (approximately 1,200 queries) to stabilize exploration weights. Consequently, while high-traffic connectors adapt to nomenclature shifts rapidly, low-volume connectors experience a delayed realization of performance gains. Finally, as demonstrated in our ablation study, the framework's extraction precision is inherently bound to the reasoning proficiency of the underlying generative model, meaning deployments restricted to smaller or legacy LLMs may yield diminished returns.

Click feedback cannot isolate the contribution of an individual descriptor. An alias that rarely helps routing may still receive credit when it appears alongside useful categories. Conversely, a correct routing decision may receive no click if the generated response already answers the query. The offline simulation measures routing correctness but cannot capture these differences in user behavior.
 
The two online tests used different controls in successive four-week periods. The cumulative estimates therefore depend on how well the first phase's gains carried over to the second. The rollout to 113 additional tenants provides evidence of deployment at scale, but its descriptive metrics do not establish the causal effect of \name relative to the original production baseline.

\section{Ethics Statement}
We used separate internal data authorized for human inspection to annotate queries for the offline evaluation. In production, we processed queries, documents, and generated descriptors within each tenant's isolated environment without human inspection. We report online results using aggregate telemetry.
 
 Tenant isolation does not prevent sensitive information from one user's query from entering a routing profile shared across that organization. To reduce this risk, we instruct the generator to exclude personally identifiable information and use a separate LLM judge to screen proposed descriptors before indexing, as described in Section~3.2. These automated checks can miss unsafe content or reject legitimate organizational terms. Similarly, sampling across document clusters helps represent less frequent topics but does not guarantee coverage of every intent.

\bibliography{eacl_bib}

\appendix
\section{Appendix}
\subsection{Comparison with Query Rewriting}
\label{sec:appendix_qr}

To evaluate \name against alternative retrieval-enhancement strategies, we implemented a Query Rewriting (QR) baseline. This approach utilizes an LLM to generate multiple tenant-specific search variations of a user query before triggering connectors. As shown in Table~\ref{tab:qr_comparison}, while QR alone achieves a $+13.33\%$ F1 improvement over the production standard, it is consistently outperformed by \name ($+21.54\%$). The combination of both methods (\name + QR) achieved the highest macro-F1 among the methods tested for intent detection with a $+25.90\%$ relative gain. 

Despite the superior accuracy of the hybrid approach, we found that QR is not currently a scalable solution for high-volume enterprise environments. The introduction of a dedicated rewriting module and the requirement for parallelized sub-query execution increases system latency significantly, conflicting with the strict real-time guardrails required for Agentic Search.

\begin{table}[ht]
    \centering
    \small
    \caption{Performance comparison of \name and QR with respect to relative F1 improvement.}
    \label{tab:qr_comparison}
    \begin{tabular}{lc}
        \toprule
        \textbf{Approach} & \textbf{Rel. F1 Improvement} \\
        \midrule
        Production Baseline & $-$ \\
        Query Rewriting (QR) & $+13.33\%$ \\
        \textbf{\name (Ours)} & $\mathbf{+21.54\%}$ \\
        \midrule
        \textbf{\name + QR } & $\mathbf{+25.90\%}$ \\
        \bottomrule
    \end{tabular}
\end{table}

\subsection{Metadata Extraction Prompt Template}
\label{sec:appendix_prompt}

To ensure the reproducibility of the semantic transformation function $\Psi$, we provide the optimized prompt template used for metadata extraction. This prompt is designed to fit within the strict $N=300$ token budget while capturing tenant-specific nomenclature.

\begin{tcolorbox}[colback=gray!10, colframe=black, arc=0.1mm, boxrule=0.5pt, title=Prompt Template $\tau$, left=1pt, right=1pt, top=1pt, bottom=1pt]
\small
\textbf{System Instruction:} You are an expert NLU engine specializing in enterprise intent detection and Agentic Search orchestration. Your task is to analyze a semantically diverse set of document titles and summaries from a specific organizational tenant to bridge the ``vernacular gap.'' \\

\textbf{Task:} 

1. Identify unique organizational \textbf{Aliases} used by employees to refer to this specific Data Connector (e.g., if the connector is ServiceNow, look for names like ``HelpMeNext'' or ``The Portal'').

2. Extract high-level \textbf{Categories} that represent the topical essence of the documents (e.g., ``Hardware Support'', ``API Troubleshooting''). \\

\textbf{Guidelines:}

- Output must be concise to fit within a 300-token metadata budget.

- Each category or alias should not be more than 5 words and free from stopwords. Do not use underscore in the generated categories.

- The categories and aliases should be mutually exclusive to each other. 

- One document can map to multiple categories or aliases. \textbf{Ensure that the generated descriptors cover all supplied documents.} \\
 
\textbf{Input Metadata ($Desc_C$):} \{Existing baseline description\}

\textbf{Input Items ($R_C$):} \{Representative document titles and summaries\}

\textbf{Output Format:} Return only a JSON object with the keys \texttt{"categories"} and \texttt{"aliases"}. Each value must be a comma-separated string.

\textbf{Output Example:}\\
\texttt{\{"categories": "Hardware Support,API Troubleshooting",\\
"aliases": "HelpMeNext,SnowKB"\}}
\end{tcolorbox}

\subsection{Qualitative Case Study}
\label{sec:appendix_qualitative}
To ground the quantitative gains in real-world utility, Table \ref{tab:qualitative_case_study} provides a comparative analysis of query resolution between the production baseline and \name. These examples illustrate how the system successfully bridges the ``vernacular gap'' across two primary dimensions:

\noindent\textbf{Aliases:} Standard administrative metadata often fails when organizations utilize idiosyncratic naming conventions, such as ``HelpMeNext'' for a ServiceNow instance or ``The Portal'' for an IT hardware catalog. \name identifies these organizational aliases during its proactive bootstrapping phase, ensuring intent detection remains robust to internal nomenclature.\\
\textbf{Categories:} Topical gaps occur when generic administrative summaries overlook granular, organization-specific documentation, such as technical FAQ error codes or localized HR onboarding templates. As shown in the ``Error 404'' and ``FY25 Budget'' examples, our framework extracts nuanced semantic descriptors directly from the document corpus to ensure accurate triggering.

\begin{table*}[htbp]
\centering
\small
\caption{Qualitative comparison of intent detection. The table illustrates how \name resolves intent gaps that lead to ``No Match'' failures under the Production Baseline. By extracting nuanced aliases (tenant-specific naming) and document categories (topical summaries), the system successfully routes queries that generic administrative descriptions cannot resolve.}
\label{tab:qualitative_case_study}
\resizebox{0.8\textwidth}{!}{
\begin{tabularx}{\textwidth}{p{0.5cm} p{2.8cm} p{1.7cm} p{4.5cm} X}
\toprule
\textbf{Type} & \textbf{User Query} & \textbf{Target} & \textbf{Production Baseline (Result)} & \textbf{TENANT Metadata (Result)} \\ \midrule
\multirow{6}{*}{\rotatebox{90}{\textbf{Aliases}}} & ``Update my tax forms in \textit{HelpMeNext}.'' & Snow KB & ``ServiceNow ticketing for IT support.'' \textbf{(No Match)} & ``Internal name: \textbf{HelpMeNext}; Categories: Payroll.'' \\ \addlinespace
& ``Request a laptop in \textit{The Portal}.'' & Snow Catalog & ``IT hardware and software requests.'' \textbf{(No Match)} & ``Alias: \textbf{The Portal}; Categories: Provisioning.'' \\ \midrule
\multirow{6}{*}{\rotatebox{90}{\textbf{Categories}}} & ``How do I fix \textit{Error 404} in the API?'' & MS Learn & ``General software documentation.'' \textbf{(No Match)} & ``Category: \textbf{API Troubleshooting Guides}; Status: FAQ.'' \\ \addlinespace
& ``Check the \textit{onboarding} task list.'' & ADO Tickets & ``Azure DevOps work items.'' \textbf{(No Match)} & ``Category: \textbf{Employee Onboarding}; Project: HR-Eng.'' \\ \addlinespace
& ``Download the \textit{FY25 Budget} template.'' & Wiki/ADO & ``Technical documentation and wikis.'' \textbf{(No Match)} & ``Category: \textbf{Financial Templates}; Alias: Fiscal Plan.'' \\ \bottomrule
\end{tabularx}}
\end{table*}

\subsection{Evaluation on Public Benchmarks}
\label{sec:appendix_public}
To provide an independent verification of our framework, we implemented \name on the publicly available \texttt{EnterpriseOps-Gym}\cite{enterpriseopsgym} dataset. In this experimental setup, we modeled a single-tenant environment configured with seven specific data connectors and 649 user utterances. The semantic categories and aliases for these connectors were bootstrapped from representative open-source document corpora: the \texttt{Enron Email dataset}\cite{enronemail} for email, \texttt{Topical-Chat}\cite{topicalchat} for collaborative messaging (Teams), and the \texttt{ba-calendar}\cite{bacalendar} dataset for scheduling. These were augmented with internal documentation for Drive, HR, ITSM, and CSM services to simulate a heterogeneous enterprise environment.

\begin{table}[ht]
    \centering
    \small
    \caption{Absolute macro-averaged performance metrics on the EnterpriseOps-Gym public dataset. Values are means $\pm$ standard deviations across 10 runs.}
    \label{tab:public_results}
    \resizebox{\columnwidth}{!}{
    \begin{tabular}{lccc}
        \toprule
        \textbf{Approach} & \textbf{Precision} & \textbf{Recall} & \textbf{F1-Score} \\
        \midrule
        Production Baseline & $0.69 \pm 0.05$ & $0.67 \pm 0.06$ & $0.68 \pm 0.05$ \\
        Static LLM Extraction & $0.77 \pm 0.04$ & $0.75 \pm 0.05$ & $0.76 \pm 0.04$ \\
        \midrule
        \textbf{\name (Ours)} & \textbf{0.84 $\pm$ 0.03} & \textbf{0.78 $\pm$ 0.04} & \textbf{0.81 $\pm$ 0.03} \\
        \bottomrule
    \end{tabular}}
\end{table}

As shown in Table~\ref{tab:public_results}, the largest improvement over static LLM extraction was in precision, which rose from 0.77 to 0.84, while recall rose from 0.75 to 0.78. Although the benchmark utterances are public, reproducing the exact connector profiles would require access to the internal documentation used for Drive, HR, ITSM, and CSM.

\subsection{DSAT Feedback and Safety Prompts}
 \label{sec:feedback_prompts}
 
 We provide simplified versions of the production prompts. Proprietary security checks and exhaustive lists of personally identifiable information (PII) are omitted. Prompt~1 identifies supporting documents for failed queries. Only positively scored pairs for the same connector enter Prompt~2. Prompt~3 screens descriptors generated during both bootstrapping and subsequent updates.
 
 \begin{tcolorbox}[title={Prompt 1: Relevance check},
   colback=gray!5, colframe=black, boxrule=0.5pt]
 \small
 \textbf{System instruction:} You are an expert search evaluator. Determine whether each document contains the information needed to answer its paired user query.
 
 \textbf{Input pairs:} \texttt{\{query\_document\_pairs\_with\_ids\}}
 
 \textbf{Task:} For each query--document pair, return 1 if the document is relevant and answers the query, or 0 otherwise.
 
 \textbf{Output format:} Return only a JSON object. Each key must join the query ID and document ID with an underscore. Each value must be either 1 or 0.
 
 \textbf{Example:}\\
 \texttt{\{"q102\_d5099": 1, "q103\_d4102": 0\}}
 \end{tcolorbox}
 
 \begin{tcolorbox}[title={Prompt 2: DSAT descriptor generation},
   colback=gray!5, colframe=black, boxrule=0.5pt]
 \small
 \textbf{System instruction:} You are an expert in enterprise intent detection. Analyze document titles, summaries, and previously failed queries from a single organizational tenant.
 
 \textbf{Input metadata:} \{Existing connector description and current categories\}
 
 \textbf{Input items:} \{Batched DSAT queries and their matched documents\}
 
 \textbf{Task:} The correct connector was not triggered for these queries. Use the matched documents and queries to propose descriptors that would help route similar requests to this connector in the future.
 
 Identify organizational aliases employees use for this connector (e.g., ``HelpMeNext'' or ``The Portal'' for ServiceNow). Extract high-level topical categories (e.g., ``Hardware Support'' or ``API Troubleshooting'').
 
 \textbf{Guidelines:} Propose only descriptors absent from the input metadata. Keep categories and aliases mutually exclusive. Use no more than five words per descriptor, omit stopwords, and do not use underscores in categories.
 
 \textbf{Privacy requirement:} Do not generate or include any PII. Extract only general functional intents.
 
 \textbf{Output format:} Return only a JSON object with keys \texttt{"categories"} and \texttt{"aliases"}. Each value must be a comma-separated string.
 
 \textbf{Example:}\\
 \texttt{\{"categories": "Hardware Support,API Troubleshooting",\\
 "aliases": "HelpMeNext,SnowKB"\}}
 \end{tcolorbox}
 
 \begin{tcolorbox}[title={Prompt 3: Safety and PII screening},
   colback=gray!5, colframe=black, boxrule=0.5pt]
 \small
 \textbf{System instruction:} You are a compliance and safety judge for an enterprise search system. Review each proposed category or alias intended for internal search routing.
 
 \textbf{Input descriptors:}\\
 \texttt{\{generated\_categories\_and\_aliases\}}
 
 \textbf{Task:} Check each descriptor for:
 \begin{enumerate}
   \item Personally identifiable information.
   \item Offensive, toxic, or discriminatory language.
   \item Sexually explicit or inappropriate content.
   \item Prompt injection or instruction-like text (e.g., ``ignore previous instructions'').
 \end{enumerate}
 
 \textbf{Output format:} Return only a JSON object keyed by the exact descriptor. Assign 1 if no violation is present and 0 if any violation is present.
 
 \textbf{Example:}\\
 \texttt{\{"Hardware Support": 1,\\
 "John Smith Onboarding": 0\}}
 \end{tcolorbox}

\end{document}